\PassOptionsToPackage{unicode}{hyperref}
\PassOptionsToPackage{hyphens}{url}
\documentclass[
  10pt,
  a4paper,
]{article}
\usepackage{xcolor}
\usepackage[margin=2cm]{geometry}
\usepackage{amsmath,amssymb}
\usepackage{iftex}
\ifPDFTeX
  \usepackage[T1]{fontenc}
  \usepackage[utf8]{inputenc}
  \usepackage{textcomp} % provide euro and other symbols
\else % if luatex or xetex
  \usepackage{unicode-math} % this also loads fontspec
  \defaultfontfeatures{Scale=MatchLowercase}
  \defaultfontfeatures[\rmfamily]{Ligatures=TeX,Scale=1}
\fi
\usepackage{lmodern}
\ifPDFTeX\else
\fi
\IfFileExists{upquote.sty}{\usepackage{upquote}}{}
\IfFileExists{microtype.sty}{% use microtype if available
  \usepackage[]{microtype}
  \UseMicrotypeSet[protrusion]{basicmath} % disable protrusion for tt fonts
}{}
\makeatletter
\@ifundefined{KOMAClassName}{% if non-KOMA class
  \IfFileExists{parskip.sty}{%
    \usepackage{parskip}
  }{% else
    \setlength{\parindent}{0pt}
    \setlength{\parskip}{6pt plus 2pt minus 1pt}}
}{% if KOMA class
  \KOMAoptions{parskip=half}}
\makeatother
\usepackage{longtable,booktabs,array}
\usepackage{calc} % for calculating minipage widths
\usepackage{etoolbox}
\makeatletter
\patchcmd\longtable{\par}{\if@noskipsec\mbox{}\fi\par}{}{}
\makeatother
\IfFileExists{footnotehyper.sty}{\usepackage{footnotehyper}}{\usepackage{footnote}}
\makesavenoteenv{longtable}
\usepackage{graphicx}
\makeatletter
\newsavebox\pandoc@box
\newcommand*\pandocbounded[1]{% scales image to fit in text height/width
  \sbox\pandoc@box{#1}%
  \Gscale@div\@tempa{\textheight}{\dimexpr\ht\pandoc@box+\dp\pandoc@box\relax}%
  \Gscale@div\@tempb{\linewidth}{\wd\pandoc@box}%
  \ifdim\@tempb\p@<\@tempa\p@\let\@tempa\@tempb\fi% select the smaller of both
  \ifdim\@tempa\p@<\p@\scalebox{\@tempa}{\usebox\pandoc@box}%
  \else\usebox{\pandoc@box}%
  \fi%
}
\def\fps@figure{htbp}
\makeatother
\providecommand{\tightlist}{%
  \setlength{\itemsep}{0pt}\setlength{\parskip}{0pt}}
\usepackage{bookmark}
\IfFileExists{xurl.sty}{\usepackage{xurl}}{} % add URL line breaks if available
\hypersetup{
  pdftitle={Operational Utility of OFIQ in Airport Face Matching Workflows},
  pdfauthor={Ted Dunstone, Biometix; Rafi Rahman, Biometix; Sommya Singh, BixeLab},
  hidelinks,
  pdfcreator={LaTeX via pandoc}}

\title{Operational Utility of OFIQ in Airport Face Matching Workflows}
\author{Ted Dunstone, Biometix \and Rafi Rahman, Biometix \and Somya
Singh, BixeLab}
\date{2026-04-17}

\begin{document}
\maketitle
\begin{abstract}
Face image quality is widely understood to influence biometric
performance, but there remains a shortage of operational studies showing
how quality behaves in live deployments with heterogeneous image
sources, realistic traveller behaviour, and time-varying environmental
conditions.\\
The results from this study indicate that paired OFIQ is strongly
associated with recognition failure risk. Lower paired quality is
associated with higher and more variable false non-match rates, while
higher paired quality corresponds to lower and more stable error. The
analysis also shows that pairwise aggregation matters materially:
maximum aggregation appears operationally optimistic, whereas minimum
and mean aggregation provide more defensible representations of pair
usability.\\
A further contribution of the paper is the examination of temporal
variation in OFIQ within the live environment. The first kiosk, used for
the enrol image, was more exposed to lighting variability, while the
second kiosk, used for the match image, was further from the window but
involved less controlled pose behaviour. The temporal patterns are
therefore interpreted not as simple time effects, but as interacting
signals of environmental exposure and presentation control. Overall, the
paper argues that OFIQ has practical value as an operational risk
indicator, a monitoring signal, and a basis for targeted intervention in
airport face recognition workflows.
\end{abstract}

\subsection{Introduction}\label{introduction}

Biometric quality assessment is often discussed as a supporting
component of recognition, yet in operational systems it frequently
determines whether a transaction proceeds smoothly, triggers fallback
handling, or fails outright. This is especially true in airport
environments, where live capture conditions are only partly controlled
and where biometric transactions occur under throughput pressure,
changing illumination, heterogeneous traveller behaviour, and mixed
image sources. In such settings, image quality should be understood not
merely as a descriptive property of a face image, but as an operational
variable affecting both reliability and service performance.

The present paper examines Open Face Image Quality, OFIQ, in a real
airport evaluation involving five vendors and two face matching tasks
that closely reflect realistic processing workflows. The first task is
kiosk-to-passport verification, where a live capture is compared against
a document image. The second task is kiosk-to-kiosk identification,
where two live captures collected at separate kiosks within a short time
interval are compared in a 1:M setting. These tasks differ materially in
source consistency, expected variability, and operational
interpretation, making them well suited to a comparative evaluation of
OFIQ as a practical quality signal.

The motivation for the work is both scientific and operational.
Scientifically, it contributes to the broader literature on
recognition-aware quality, in which a useful quality measure is one that
is meaningfully associated with downstream recognition performance
rather than visual appearance alone.\footnote{Q. Meng, S. Zhao, Z. Huang
  and F. Zhou, ``MagFace: A Universal Representation for Face
  Recognition and Quality Assessment,'' presented at CVPR 2021. The
  paper reports that feature magnitude increases with recognisability
  and can act as a quality indicator for face recognition.~}
Operationally, it addresses a practical question for airport and border
settings: whether OFIQ can support quality monitoring, triage, and
intervention in workflows where one image may be document-derived and
the other acquired under semi-constrained live conditions.\footnote{The
  German Federal Office for Information Security, BSI, describes OFIQ as
  an open-source framework intended to enable transparent and detailed
  quality assessment of facial images.~} \footnote{ISO states that
  ISO/IEC 29794-5:2025 recognises OFIQ as the reference implementation
  for the requirements of the standard.~}

In particular tthis paper asks how OFIQ behaves in a live environment,
whether pairwise aggregation changes the conclusions, and what the
observed relationships imply for real biometric operations.

\subsection{Related Work}\label{related-work}

The relationship between face image quality and recognition performance
has been studied for many years, with prior work showing that image
degradation, pose, blur, occlusion, illumination, and misalignment can
materially reduce recognition reliability. More recent work has sought
to formalise this relationship by linking face quality not only to image
properties, but also to the recognisability of the underlying
representation. This line of thinking is important because operational
systems require quality indicators that correspond to transaction risk
rather than aesthetic judgement alone.

A useful reference point is MagFace, which proposes a recognition-aware
embedding in which feature magnitude reflects sample recognisability,
with larger magnitudes corresponding to samples more likely to be
recognised successfully.\footnote{Q. Meng, S. Zhao, Z. Huang and F.
  Zhou, ``MagFace: A Universal Representation for Face Recognition and
  Quality Assessment,'' presented at CVPR 2021. The paper reports that
  feature magnitude increases with recognisability and can act as a
  quality indicator for face recognition.~} MagFace is not the same as
OFIQ, nor is it designed for the same operational role, but it reflects
the broader research direction toward quality measures that are
meaningful in relation to biometric performance. The present paper
aligns with that perspective by evaluating whether OFIQ behaves as a
performance-relevant signal in an operational setting rather than only
as a standards-oriented quality descriptor.

OFIQ occupies a particularly important place in this landscape because
it is designed as an open and standard-aligned framework for face image
quality assessment. It is closely associated with ISO/IEC 29794-5 and is
positioned as the reference implementation for that standard, giving it
practical significance in public-sector and high-assurance biometric
deployments.\footnote{The German Federal Office for Information
  Security, BSI, describes OFIQ as an open-source framework intended to
  enable transparent and detailed quality assessment of facial images.~}\footnote{ISO
  states that ISO/IEC 29794-5:2025 recognises OFIQ as the reference
  implementation for the requirements of the standard.~}\footnote{The
  OFIQ project repository states that OFIQ is a software library for
  computing facial image quality and is the reference implementation for
  ISO/IEC 29794-5. ~} This makes it especially suitable for airport
analysis, where transparency, comparability, and operational
interpretability are critical.

While many published studies focus on controlled datasets, benchmark
protocols, or algorithm-specific quality measures, there is still
limited published evidence showing how standardised quality metrics
perform in live service environments. This is the gap addressed here.
The contribution of the present work is not to introduce a new quality
algorithm, but to evaluate OFIQ in a setting that more closely resembles
deployment conditions and decision contexts.

\subsection{Study Objectives}\label{study-objectives}

The primary objective of this paper is to evaluate the operational
utility of OFIQ in an airport environment. Utility is defined here in a
practical sense: whether OFIQ meaningfully stratifies biometric failure
risk, whether it does so across distinct task types, and whether it
provides an interpretable basis for monitoring and intervention.

A second objective is to examine pairwise OFIQ rather than image-level
OFIQ in isolation. Matching outcomes depend on both images in the
comparison, and pairwise quality therefore becomes a modelling problem
rather than a direct observation. This paper considers three aggregation
rules, minimum, mean, and maximum, and evaluates which appears most
defensible in relation to the observed performance outcomes.

A third objective is to interpret OFIQ not only as an explanatory
variable for biometric errors, but also as an operational monitoring
signal. The temporal analysis is included to explore whether quality
varies across the day in ways that may reveal environmental or
procedural effects. In this context, the two kiosk positions are
important: the first kiosk was more exposed to lighting variation, while
the second kiosk was less affected by the window but involved less
controlled pose behaviour.

The research questions addressed are as follows:

\begin{itemize}
\tightlist
\item
  Does paired OFIQ stratify false non-match risk in kiosk-to-passport
  verification
\item
  Does paired OFIQ stratify false non-identification risk in
  kiosk-to-kiosk identification
\item
  Which pairwise aggregation rule, minimum, mean, or maximum, best
  reflects operational behaviour
\item
  Does OFIQ vary over time in a way that reveals environmental or
  capture-process effects
\item
  What do the resulting patterns imply for quality controls in airport
  deployments
\end{itemize}

\subsection{Operational Context}\label{operational-context}

The trial was conducted in an airport environment and involved five face
matching vendors. The analysis covers two realistic workflows. The first
is 1:1 verification between a live kiosk image and a passport image.
This is the more operationally difficult of the two tasks because it
involves a cross-source comparison between a contemporaneous capture and
a document image that may differ in age, framing, compression history,
and capture conditions.

The second workflow is 1:M identification using two kiosk images
collected at separate kiosks with only a short time interval between
acquisition events. This use case is still operationally realistic, but
it is structurally different from passport verification because both
images are live captures from broadly similar environments. That reduces
some sources of mismatch while preserving real-world variability in
traveller behaviour, lighting, alignment, and presentation.

The two-kiosk arrangement is central to the interpretation of the
temporal analysis. The first kiosk image, referred to here as the enrol
image, was obtained in a location subject to greater lighting variation.
The second kiosk image, referred to here as the match image, was
acquired further from the window, but under conditions in which people
were less controlled in pose. Temporal patterns in OFIQ should therefore
be interpreted as reflecting a mix of environmental exposure and
presentation behaviour, rather than a single generic hour-of-day effect.

These characteristics make the airport setting especially useful for
evaluating OFIQ. It is neither a tightly controlled laboratory
environment nor a completely unconstrained surveillance setting.
Instead, it represents the semi-constrained operational middle ground in
which quality metrics are most likely to be used for service assurance,
threshold governance, recapture prompts, and workflow optimisation.

OpenBQ\footnote{OpenBQ, open-source biometric quality analsyis tool,
  \url{https://www.openbq.com} , released by Biometix Pty Ltd.} was used
as the wrapper to run the OFIQ algorithm on the data. OpenBQ allowed for
adaptability in calling different quality algorithms, ease of deployment
on servers and scalability benefits.

\subsection{Data and Evaluation
Design}\label{data-and-evaluation-design}

The paper is based on three supplied analyses. The first is a
verification boxplot showing false non-match rate, FNMR, by paired OFIQ
bin across five engines and three pairwise aggregation rules. The second
is an identification boxplot showing false non-identification rate,
FNIR, by paired OFIQ bin using the same aggregation framework. The third
is a temporal quality plot showing hour of day versus OFIQ for enrol and
match streams, filtered to hours with count greater than or equal to 50.

The pairwise quality design is methodologically important. For each
comparison pair, OFIQ was aggregated using minimum, mean, and maximum.
These three alternatives encode different assumptions about how image
quality combines in a matching transaction. Minimum aggregation reflects
a weakest-link interpretation. Mean aggregation treats pair quality as
jointly determined by both images. Maximum aggregation implies a
compensatory model in which one strong image can offset one weak image.
One of the core questions of this paper is which of these assumptions
best matches observed biometric performance.

Table 1 summarises the principal analytical components.

{\def\LTcaptype{none} % do not increment counter
\begin{longtable}[]{@{}ll@{}}
\toprule\noalign{}
Table 1. Summary of evaluation components & Description \\
\midrule\noalign{}
\endhead
\bottomrule\noalign{}
\endlastfoot
Environment & Airport trial \\
Vendors & Five face matching vendors \\
Verification task & 1:1 kiosk image to passport image \\
Identification task & 1:M kiosk image to kiosk image \\
Quality metric & OFIQ \\
Pair aggregation & Minimum, mean, maximum \\
Verification outcome & FNMR \\
Identification outcome & FNIR \\
Temporal analysis & Hour versus OFIQ for enrol and match streams \\
Temporal filter & Hourly count greater than or equal to 50 \\
\end{longtable}
}

\subsection{Verification Results: Kiosk-to-Passport
Matching}\label{verification-results-kiosk-to-passport-matching}

The verification analysis shows a strong inverse relationship between
paired OFIQ and FNMR across all five matchers. Performance is poorest in
lower-quality bins, particularly below paired OFIQ 40, where false
non-match rates are both higher and more variable. As pair quality
improves, FNMR declines and the spread of results narrows, indicating
that higher-quality pairs are associated not only with better average
performance but also with greater stability across engines.

This is the strongest empirical result in the paper. It suggests that
paired OFIQ is not merely correlated with image appearance but is
materially associated with operational verification risk. In the airport
context, that is highly significant because kiosk-to-passport
verification is a realistic and demanding workflow. The two images
differ in source, capture assumptions, and likely age, yet OFIQ still
appears to stratify failure probability in a clear and interpretable
way.

The low-quality tail appears to be especially important. It is in these
bins that both the central tendency and the variability of FNMR
deteriorate most noticeably. In operational terms, this implies that
quality-based intervention is likely to be most valuable when focused on
the poorest-quality transactions rather than on marginal improvements in
already acceptable images. This aligns with a practical airport strategy
in which quality controls are used to identify likely failure cases
before those failures manifest as traveller disruption or manual
fallback.

A second important observation is that engine behaviour diverges more
strongly at low paired quality. This suggests that poor quality is not
simply an absolute performance burden; it is also the regime in which
algorithmic differences are most exposed. Evaluations that do not
control for quality may therefore conflate engine characteristics with
differing sensitivity to the low-quality tail.

\begin{figure}
\centering
\pandocbounded{\includegraphics[keepaspectratio,alt={Verification FNMR by paired OFIQ bin across five engines and five aggregation rules}]{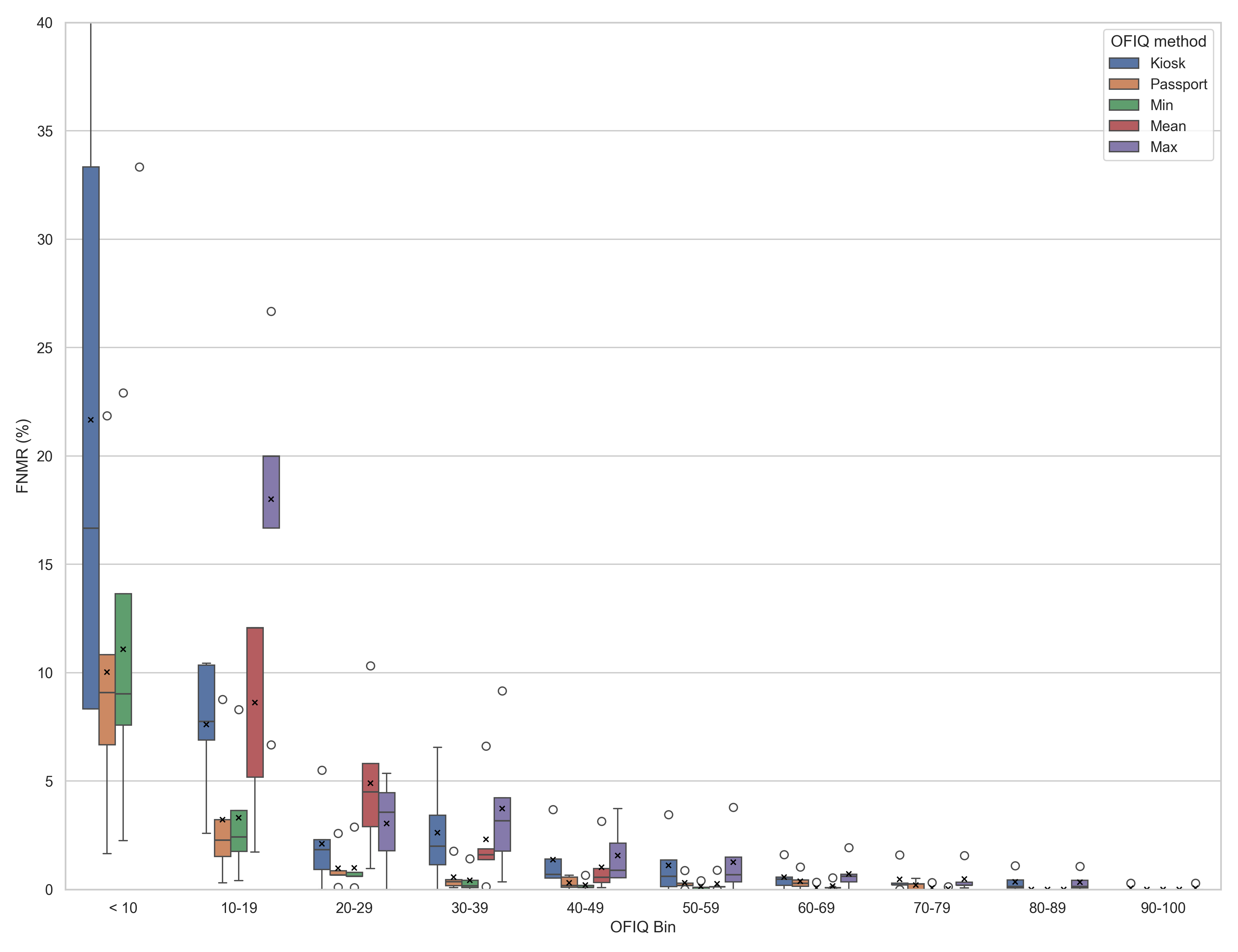}}
\caption{Verification FNMR by paired OFIQ bin across five engines and
five aggregation rules}
\end{figure}

{\def\LTcaptype{none} % do not increment counter
\begin{longtable}[]{@{}
  >{\raggedright\arraybackslash}p{(\linewidth - 20\tabcolsep) * \real{0.0656}}
  >{\raggedleft\arraybackslash}p{(\linewidth - 20\tabcolsep) * \real{0.1885}}
  >{\raggedleft\arraybackslash}p{(\linewidth - 20\tabcolsep) * \real{0.0410}}
  >{\raggedleft\arraybackslash}p{(\linewidth - 20\tabcolsep) * \real{0.1639}}
  >{\raggedleft\arraybackslash}p{(\linewidth - 20\tabcolsep) * \real{0.0410}}
  >{\raggedleft\arraybackslash}p{(\linewidth - 20\tabcolsep) * \real{0.1230}}
  >{\raggedleft\arraybackslash}p{(\linewidth - 20\tabcolsep) * \real{0.0410}}
  >{\raggedleft\arraybackslash}p{(\linewidth - 20\tabcolsep) * \real{0.1230}}
  >{\raggedleft\arraybackslash}p{(\linewidth - 20\tabcolsep) * \real{0.0410}}
  >{\raggedleft\arraybackslash}p{(\linewidth - 20\tabcolsep) * \real{0.1311}}
  >{\raggedleft\arraybackslash}p{(\linewidth - 20\tabcolsep) * \real{0.0410}}@{}}
\toprule\noalign{}
\begin{minipage}[b]{\linewidth}\raggedright
OFIQ bin
\end{minipage} & \begin{minipage}[b]{\linewidth}\raggedleft
Transaction FNMR median
\end{minipage} & \begin{minipage}[b]{\linewidth}\raggedleft
count
\end{minipage} & \begin{minipage}[b]{\linewidth}\raggedleft
Template FNMR median
\end{minipage} & \begin{minipage}[b]{\linewidth}\raggedleft
count
\end{minipage} & \begin{minipage}[b]{\linewidth}\raggedleft
Min FNMR median
\end{minipage} & \begin{minipage}[b]{\linewidth}\raggedleft
count
\end{minipage} & \begin{minipage}[b]{\linewidth}\raggedleft
Max FNMR median
\end{minipage} & \begin{minipage}[b]{\linewidth}\raggedleft
count
\end{minipage} & \begin{minipage}[b]{\linewidth}\raggedleft
Mean FNMR median
\end{minipage} & \begin{minipage}[b]{\linewidth}\raggedleft
count
\end{minipage} \\
\midrule\noalign{}
\endhead
\bottomrule\noalign{}
\endlastfoot
\textless{} 10 & 9.09 & 601 & 16.67 & 60 & 9.02 & 661 & & 0 & 66.67 &
15 \\
10-19 & 2.29 & 3271 & 7.76 & 579 & 2.43 & 3700 & 20.00 & 150 & 12.07 &
290 \\
20-29 & 0.67 & 5201 & 1.83 & 1090 & 0.61 & 5731 & 3.57 & 560 & 4.50 &
1553 \\
30-39 & 0.36 & 5635 & 2.00 & 1753 & 0.17 & 5969 & 3.18 & 1419 & 1.61 &
4022 \\
40-49 & 0.19 & 5327 & 0.70 & 2845 & 0.09 & 5349 & 0.88 & 2823 & 0.56 &
6205 \\
50-59 & 0.19 & 5158 & 0.61 & 4065 & 0.10 & 4864 & 0.69 & 4359 & 0.13 &
7883 \\
60-69 & 0.29 & 3402 & 0.47 & 5279 & 0.00 & 2988 & 0.61 & 5693 & 0.08 &
6432 \\
70-79 & 0.25 & 1976 & 0.22 & 6946 & 0.00 & 1534 & 0.20 & 7388 & 0.00 &
3711 \\
80-89 & 0.00 & 575 & 0.15 & 6846 & 0.00 & 370 & 0.14 & 7051 & 0.00 &
1025 \\
90-100 & 0.00 & 35 & 0.00 & 1718 & 0.00 & 15 & 0.00 & 1738 & 0.00 &
45 \\
\end{longtable}
}

Table 1:

\subsection{Verification Results: Effect of Pairwise
Aggregation}\label{verification-results-effect-of-pairwise-aggregation}

The verification figure indicates that aggregation choice materially
affects interpretation. Maximum aggregation produces the highest and
most volatile FNMR profile, particularly in lower-quality bins. This
implies that using the better of the two image qualities to represent
the pair overstates operational usability and obscures the contribution
of the weaker image.

This matters especially in kiosk-to-passport verification. In such a
comparison, a high-quality live kiosk image cannot reliably compensate
for a weak passport image, nor can a high-quality passport image fully
offset a weak live capture. The transaction is constrained by the
information content available across both images. The verification
outcomes are therefore more consistent with a weakest-link or
joint-quality interpretation than with a best-image interpretation.

Minimum and mean aggregation appear more operationally defensible.
Minimum aggregation is conservative and reflects the intuition that the
weaker image often governs recognisability. Mean aggregation is slightly
less conservative, but still represents a plausible summary of pair
usability. Both seem better aligned than maximum with the observed
pattern of declining error as pair quality rises.

The implication is not merely academic. Aggregation choice affects
dashboards, thresholds, quality alerts, vendor comparison, and
quality-based triage logic. If an airport operator were to rely on
maximum aggregation, low-quality risk would likely be underestimated.
For practical assurance purposes, minimum and mean are the more credible
choices, with minimum especially suitable for conservative operational
decision support.

\subsection{Identification Results: Kiosk-to-Kiosk
Matching}\label{identification-results-kiosk-to-kiosk-matching}

The identification analysis shows the same overall direction of effect
as verification, but with a different shape. Lower paired OFIQ is
associated with higher FNIR, and the most pronounced degradation is
concentrated in the lowest quality bins. Once pair quality moves above
the lowest range, the identification error profile appears to improve
quickly and then remain relatively low across much of the remaining OFIQ
range.

This is consistent with the structure of the task. Kiosk-to-kiosk
identification compares two live captures acquired in broadly similar
environments and within a short time interval. Compared with
kiosk-to-passport verification, this reduces some of the source mismatch
that can amplify quality effects. The task is still operationally
variable, but the data suggest that once both images clear a minimum
usability floor, identification becomes comparatively robust.

The practical implication is that OFIQ remains useful in identification,
but perhaps in a slightly different way. In verification, the quality
signal appears informative across a broader range of bins. In
identification, its main operational value may lie in identifying and
controlling the extreme low-quality tail, where the miss burden is most
concentrated. Beyond that region, quality still matters, but its
incremental explanatory power may be lower.

This distinction is important for deployment. It suggests that a single
quality framework can support multiple workflows, but the intervention
policy should differ by task. Verification may warrant broader
OFIQ-aware controls, while identification may benefit more from targeted
handling of the worst-quality transactions.

\begin{figure}
\centering
\pandocbounded{\includegraphics[keepaspectratio,alt={Identification FNIR by paired OFIQ bin across five engines and three aggregation rules}]{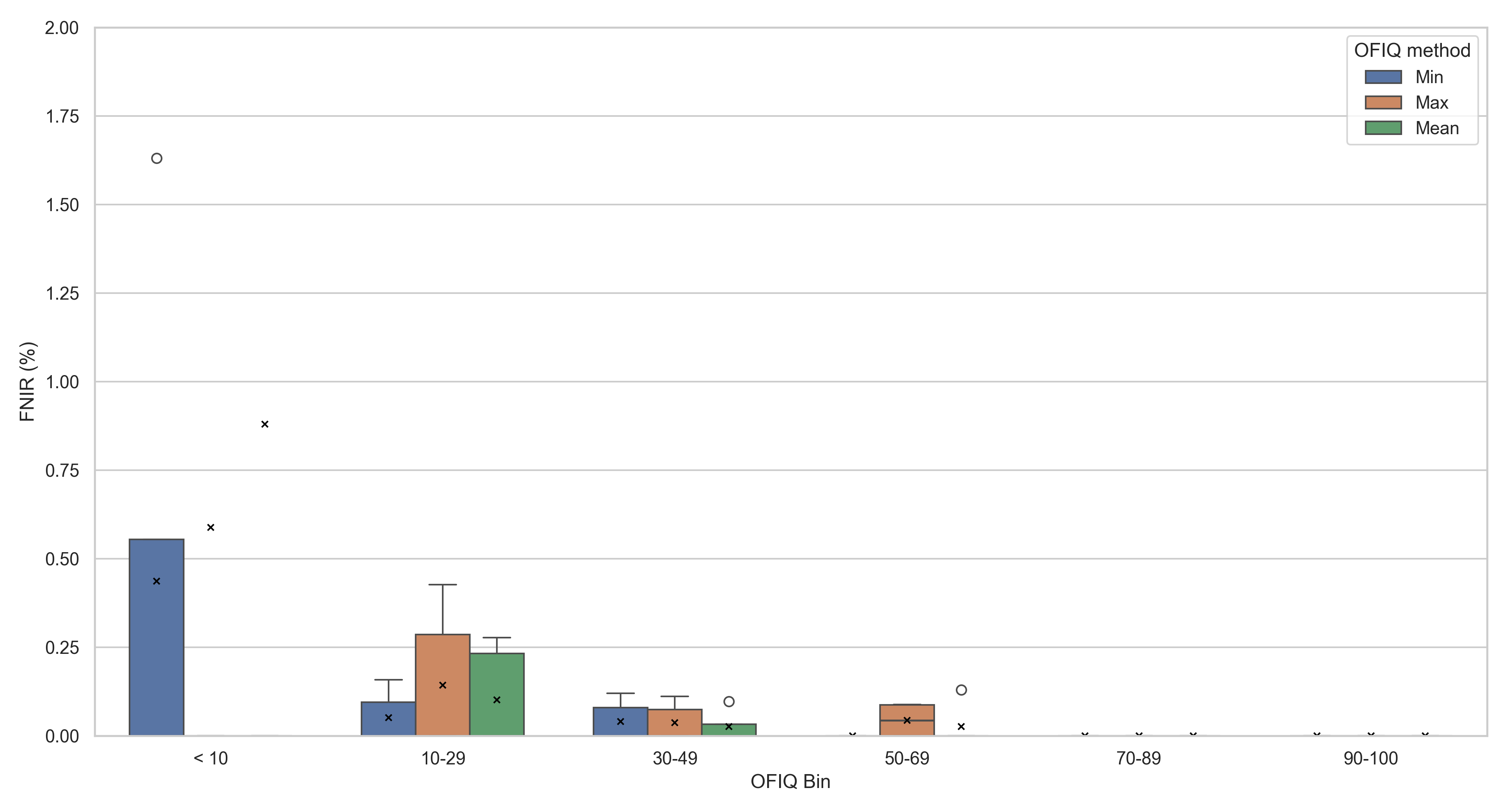}}
\caption{Identification FNIR by paired OFIQ bin across five engines and
three aggregation rules}
\end{figure}

\subsection{Identification Results: Effect of Pairwise
Aggregation}\label{identification-results-effect-of-pairwise-aggregation}

The identification figure again suggests that maximum aggregation is the
least plausible representation of pair usability. In the low-quality
region, maximum aggregation produces a pattern that is less stable and
less operationally convincing than minimum or mean aggregation. This
supports the broader conclusion that pairwise quality should not be
summarised optimistically in operational face matching studies.

At the same time, the identification results indicate that aggregation
choice matters most in the low-quality tail. Once pair quality rises
above the worst bins, the three aggregation approaches appear to
converge more closely in practical terms because FNIR becomes small
across much of the range. This is consistent with the idea that
kiosk-to-kiosk identification is more tolerant of moderate variation
once both images are broadly usable.

For reporting and governance, the lesson is straightforward. Minimum
aggregation remains the safest basis for conservative interpretation,
while mean aggregation provides a reasonable descriptive alternative.
Maximum aggregation should be avoided where the objective is operational
risk estimation, because it systematically presents pairs as better than
they function in practice.

This finding strengthens the argument that pairwise quality is a
modelling construct and that the aggregation rule should be justified
explicitly. In this dataset, assumptions closer to a weakest-link or
shared-information model appear much more consistent with observed
behaviour than assumptions based on best-image compensation.

\subsection{Temporal Variation in
OFIQ}\label{temporal-variation-in-ofiq}

The temporal analysis adds an important operational dimension to the
quality assessment. Rather than asking only whether OFIQ explains
biometric outcomes, it asks whether OFIQ itself varies across the
operational day. The supplied plot shows hourly OFIQ values for the
enrol and match streams after filtering to periods with at least 50
observations, together with linear trend lines and reported
correlations.

The key interpretive clarification is that the two streams correspond to
different physical capture contexts. The enrol stream corresponds to the
first kiosk image, which was more exposed to lighting variation. The
match stream corresponds to the second kiosk image, which was further
from the window but where people were less controlled in pose. These
differences are highly consequential because they imply that
time-related quality variation is interacting with distinct capture
constraints in the two streams.

The plotted trends suggest that enrol quality declines with hour in the
filtered sample, while match quality increases. The most plausible
interpretation is not that time itself affects OFIQ in opposite
directions, but that changing operational conditions interact
differently with the two kiosk environments. At the first kiosk, greater
sensitivity to changing ambient light may produce quality degradation
over the sampled period. At the second kiosk, the reduced influence of
the window may stabilise lighting, while traveller presentation
behaviour, including pose variation, becomes the more important
determinant of quality.

This pattern is operationally meaningful because it demonstrates that
OFIQ can function as a service-monitoring signal. A quality dashboard
can reveal not just whether one stream is performing worse than another,
but why. In this case, the two streams point to two different
intervention classes: environmental control for the first kiosk and
presentation control or traveller guidance for the second. That
distinction would be missed if OFIQ were analysed only as a static image
metric.

A further implication is that future work should explicitly segment the
data by daylight, twilight, and night rather than relying on hour alone.
In an airport setting, the interaction between natural light, interior
illumination, capture geometry, and traveller behaviour is likely to be
more meaningful when grouped by lighting regime. Such an extension would
be highly valuable in strengthening the causal interpretation of the
temporal results.

\begin{figure}
\centering
\pandocbounded{\includegraphics[keepaspectratio,alt={Hour of day versus OFIQ for enrol and match streams}]{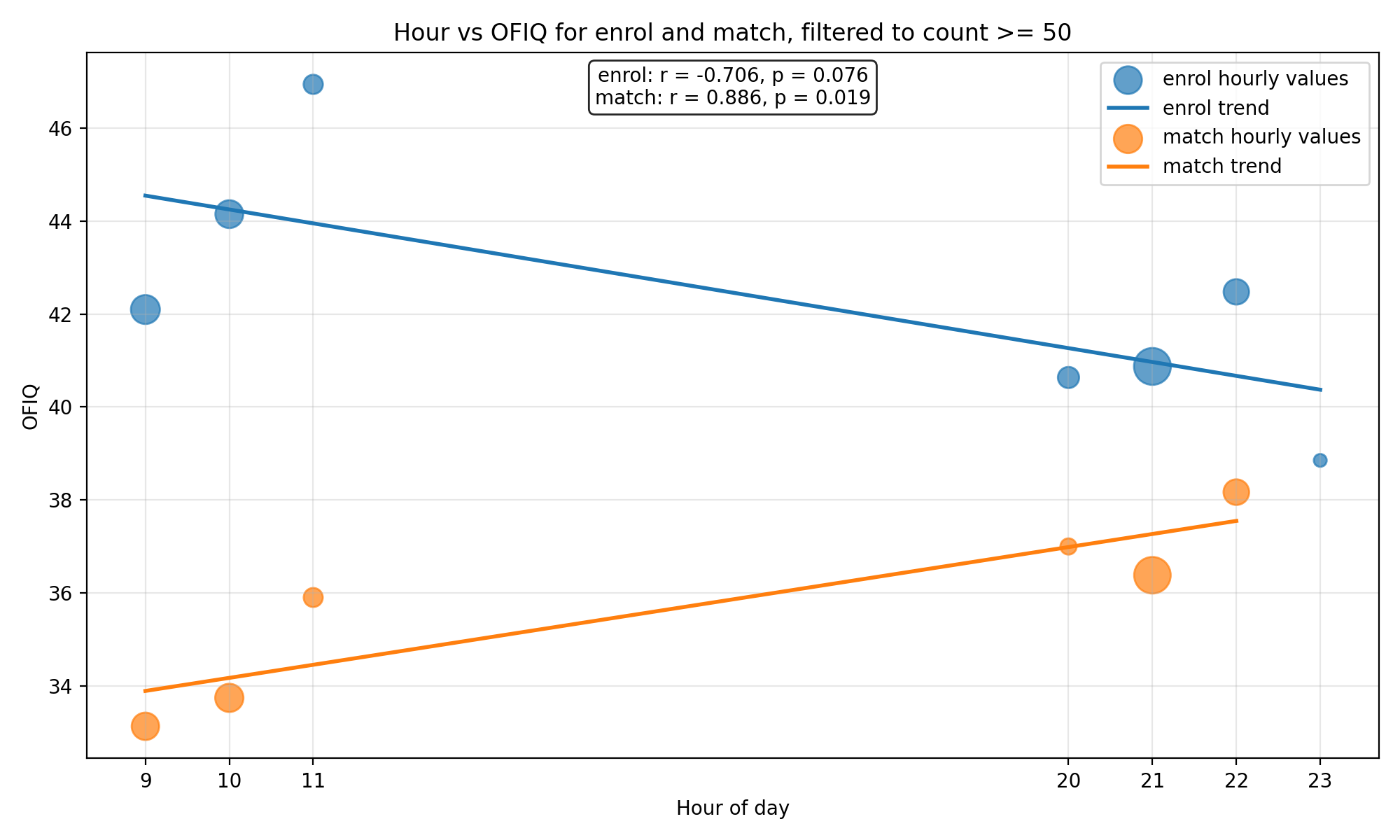}}
\caption{Hour of day versus OFIQ for enrol and match streams}
\end{figure}

\subsection{Discussion}\label{discussion}

The analysis supports a clear conclusion: OFIQ is a useful operational
quality signal in this airport environment. In kiosk-to-passport
verification, paired OFIQ is strongly associated with false non-match
risk, and the relationship is both visually strong and operationally
intuitive. Lower-quality pairs fail more often and do so with greater
cross-engine variability. This is precisely the sort of behaviour
required of a quality indicator intended for real-world use.

The kiosk-to-kiosk identification results reinforce the same broad
conclusion while showing that the operational role of quality differs by
workflow. Identification appears more robust once quality rises above
the lowest bins, which suggests that the principal benefit of OFIQ in
this setting may be to detect and reduce the extreme poor-quality tail
rather than to finely rank already usable transactions. This nuance is
important because it shows that quality policy should be task-specific
rather than generic.

The most methodologically significant finding concerns pair aggregation.
Maximum aggregation is too optimistic for operational interpretation in
both workflows. Minimum and mean aggregation are more credible because
they align better with the observed behaviour of the matching process.
This is particularly important for mixed-source verification, where the
weaker image often remains the limiting factor. In operational practice,
a quality model that exaggerates pair usability can produce misleading
dashboards and delayed interventions.

The temporal findings broaden the significance of OFIQ beyond post hoc
explanation of biometric errors. OFIQ can also reveal process and
environment effects. In the present case, the two kiosk streams point to
distinct quality constraints: lighting variation at the first kiosk and
reduced presentation control at the second. This makes OFIQ useful not
only for evaluating biometric systems, but also for diagnosing
operational settings and prioritising corrective actions.

More broadly, the results align with the recognition-aware quality
perspective found in the literature. A useful quality metric is one that
corresponds to biometric utility and transaction risk, not just image
appearance.\footnote{Q. Meng, S. Zhao, Z. Huang and F. Zhou, ``MagFace:
  A Universal Representation for Face Recognition and Quality
  Assessment,'' presented at CVPR 2021. The paper reports that feature
  magnitude increases with recognisability and can act as a quality
  indicator for face recognition.~} The present airport analysis
suggests that OFIQ behaves in that way and therefore has real value as
part of operational biometric
assurance.\footnote{The German Federal Office for Information Security,
  BSI, describes OFIQ as an open-source framework intended to enable
  transparent and detailed quality assessment of facial images.~}\footnote{ISO
  states that ISO/IEC 29794-5:2025 recognises OFIQ as the reference
  implementation for the requirements of the standard.~}\footnote{The
  OFIQ project repository states that OFIQ is a software library for
  computing facial image quality and is the reference implementation for
  ISO/IEC 29794-5. ~}

\subsection{Practical Implications for Airport
Operations}\label{practical-implications-for-airport-operations}

The findings have direct implications for airport and border processing
environments. First, paired OFIQ can be used as a risk stratification
variable within operational monitoring. Low-quality transactions can be
flagged for recapture, traveller guidance, or fallback before they
result in visible processing failures. This is likely to be particularly
valuable in kiosk-to-passport verification, where the
quality-performance relationship appears strongest.

Second, the results support designing quality controls around pairwise
minimum or mean OFIQ rather than maximum OFIQ. In practice, a
minimum-based rule is more conservative and more aligned with the
evidence. For service assurance, that is usually preferable because it
reduces the chance that a weak image will be masked by an unusually
strong counterpart.

Third, the temporal analysis shows that OFIQ can help distinguish
between environmental and behavioural causes of degraded quality. For
the first kiosk, mitigation may include improved shielding from natural
light, illumination adjustment, or revised placement. For the second
kiosk, mitigation may include changes to capture guidance, traveller
instruction, interface prompts, or camera alignment intended to reduce
pose variability.

These interventions illustrate the main operational value of OFIQ. The
metric is not only useful for after-the-fact reporting. It can support
live service governance by linking biometric outcomes to concrete
remediable conditions in the deployment environment.

\subsection{Limitations}\label{limitations}

The temporal analysis is exploratory. Although the observed trends are
plausible and operationally meaningful, they do not by themselves prove
causality. The patterns may also reflect changes in traveller mix, queue
pressure, or unobserved operational conditions. A future analysis would
combine OFIQ with direct environmental measures, kiosk metadata, and
longer replication.

Another limitation is that the paper analyses pairwise OFIQ through
summary aggregations but does not yet decompose source-specific
contributions directly. For kiosk-to-passport verification in
particular, it would be valuable to model passport-image OFIQ and
kiosk-image OFIQ separately, as well as their interaction, to determine
how asymmetry influences performance.

\subsection{Conclusion}\label{conclusion}

This paper presents an operational evaluation of OFIQ in airport face
matching workflows involving five vendors and two realistic task types.
The results show that paired OFIQ is strongly associated with biometric
failure risk, most clearly in kiosk-to-passport verification, where
lower-quality pairs are linked to higher and more variable FNMR. In
kiosk-to-kiosk identification, the same overall relationship is present,
although the main burden appears concentrated in the lowest-quality
tail.

The analysis also shows that pairwise aggregation is not a secondary
reporting choice but a substantive modelling decision. Maximum
aggregation appears too optimistic for operational interpretation
because it obscures the effect of the weaker image in the pair. Minimum
and mean aggregation are more defensible, with minimum especially
suitable for conservative operational decision support in mixed-source
verification settings.

The temporal results extend the relevance of OFIQ from performance
explanation to operational diagnosis. Because the first kiosk was more
affected by lighting variation and the second was more affected by pose
control, the observed trends point to different intervention
opportunities across the two streams. This reinforces the value of OFIQ
as a practical monitoring signal within live deployments.

The overall conclusion is that OFIQ appears to function effectively as
an operational risk indicator in real airport processing. Its greatest
value is likely to come from monitoring and reducing the low-quality
tail, selecting defensible pairwise aggregation rules, and using quality
patterns to guide targeted changes in capture environment and traveller
interaction.

\subsection{Recommendations}\label{recommendations}

The following recommendations arise from the analysis:

\begin{itemize}
\tightlist
\item
  Use paired OFIQ as a standard stratification variable in airport
  biometric evaluations
\item
  Prefer minimum or mean pair aggregation over maximum in operational
  reporting
\item
  Target interventions at the low-quality tail, especially in
  kiosk-to-passport verification
\item
  Separate environmental and behavioural quality drivers when analysing
  multi-kiosk workflows
\item
  Extend the temporal analysis to daylight, twilight, and night regimes
\item
  Add raw counts, confidence intervals, and continuous failure models
  for publication
\item
  Analyse source-specific OFIQ contributions separately in
  kiosk-to-passport verification
\item
  Use OFIQ within operational dashboards for kiosk health, recapture
  prompts, and service assurance
\end{itemize}

\subsection{Future Work}\label{future-work}

Future analysis will look to compare the OFIQ-based operational quality
monitoring with alternative quality signals, would help clarify whether
OFIQ's main advantage lies in standardisation, interpretability, or
predictive power, and how those trade-offs should be managed in
high-assurance deployments.\footnote{Q. Meng, S. Zhao, Z. Huang and F.
  Zhou, ``MagFace: A Universal Representation for Face Recognition and
  Quality Assessment,'' presented at CVPR 2021. The paper reports that
  feature magnitude increases with recognisability and can act as a
  quality indicator for face recognition.~} \footnote{The German Federal
  Office for Information Security, BSI, describes OFIQ as an open-source
  framework intended to enable transparent and detailed quality
  assessment of facial images.~}

\end{document}